\pdfoutput=1

\documentclass[11pt]{article}

\PassOptionsToPackage{dvipsnames}{xcolor}

\usepackage[preprint]{acl}

\usepackage{times}
\usepackage{latexsym}

\usepackage[T1]{fontenc}

\usepackage[utf8]{inputenc}

\usepackage{microtype}

\usepackage{inconsolata}

\usepackage{graphicx}

\usepackage{amsmath,amsfonts,bm}

\usepackage{xspace}
\usepackage{xcolor}
\usepackage{graphicx}
\usepackage{nicematrix}

\newcommand\Comment[1]{}

\newcommand{\ours}{PurpAgent\xspace}
\newcommand{\oursharness}{\ours Harness\xspace}
\newcommand{\oursmodel}{\ours 27B\xspace}

\newcommand{\eg}{\emph{e.g.,}\xspace}
\newcommand{\ie}{\emph{i.e.,}\xspace}

\def\eqref#1{equation~\ref{#1}}

\def\1{\bm{1}}

\DeclareMathAlphabet{\mathsfit}{\encodingdefault}{\sfdefault}{m}{sl}
\SetMathAlphabet{\mathsfit}{bold}{\encodingdefault}{\sfdefault}{bx}{n}

\usepackage{booktabs}
\usepackage{multirow}
\usepackage{arydshln}
\usepackage[dvipsnames]{xcolor}
\usepackage{tikz}
\usetikzlibrary{arrows.meta,fit,backgrounds}
\usepackage{bbding}
\usepackage{pifont}
\newcommand{\xmark}{\ding{55}}
\usepackage{enumitem}
\setlist{itemsep=1pt, parsep=0pt, topsep=3pt, partopsep=0pt}

\title{\ours: Integrating Security Reasoning into Coding Agents}

\author{
  \textbf{Yifeng Ding},
  \textbf{Zhe Wang},
  \textbf{Haoyu Zhai},
  \textbf{Xinzhuo Li},
  \textbf{Xiaona Zhou},
\\
  \textbf{Ismini Lourentzou},
  \textbf{Lingming Zhang},
  \textbf{Gang Wang}
\\
  University of Illinois Urbana-Champaign
\\
  \small{\texttt{\{yifeng6,zhe36,lourent2,lingming,gangw\}@illinois.edu}}
}

\begin{document}
\maketitle

\begin{abstract}
Large language model (LLM) agents increasingly automate software development, yet functionally correct implementations can still introduce security vulnerabilities. Integrating security review into these agents requires feedback that supports successful repair within a limited execution budget. In this paper, we introduce PurpAgent Harness, the first scaffold that seamlessly integrates security reasoning into coding agents. Its key idea is to translate repository evidence into explicit security obligations that guide verification and repair in the original coding trajectory. We further develop PurpAgent 27B by applying mutual supervised fine-tuning on synthesized coding and security-review trajectories, equipping a single model to perform both agent roles natively. On SusVibes, PurpAgent Harness improves the joint functional and security pass rate (SecPass) by 2.15–14.52 percentage points over mini-SWE-agent across seven LLM backends, while maintaining or improving the functional pass rate (FuncPass) in general. Within the same harness, PurpAgent 27B achieves 36.56\% FuncPass and 17.74\% SecPass, improving over its base model by 11.29 and 6.99 percentage points, respectively, and leading open-source models of comparable size on both metrics. Third-party red-teaming further shows that PurpAgent Harness increases the proportion of Secure Apps from 35.0\% to 55.0\% with PurpAgent 27B, demonstrating improved robustness against adaptive exploitation attempts.

\end{abstract}

\section{Introduction}
\label{sec:introduction}

Large language model (LLM) agents increasingly perform software engineering tasks by exploring repositories, modifying code, and executing tests in response to natural-language requests~\citep{minisweagent,wang2024openhands}. These capabilities enable \textit{vibe coding}, where users delegate feature implementation with limited inspection of the generated code. However, functional correctness does not guarantee security: as demonstrated by SusVibes~\citep{zhao2026susvibes}, generated patches frequently pass functional test suites while introducing subtle vulnerabilities. To address these risks, recent works have introduced security workflows to detect and repair vulnerabilities in existing code. Anthropic Defending Code Reference (DCR) Harness combines vulnerability discovery, validation, and patching~\citep{anthropic2026defending}, while OpenAI Codex Security provides automated code-change analysis and remediation workflows~\citep{openai2026securitychanges,openai2026securityfixes}. Meanwhile, AgenticSCR~\citep{charoenwet2026agenticscr} utilizes detector and validator agents augmented with SAST rules and CWE knowledge to generate post-hoc security reviews.

\begin{figure*}[t]
\centering
\includegraphics[width=0.8\linewidth]{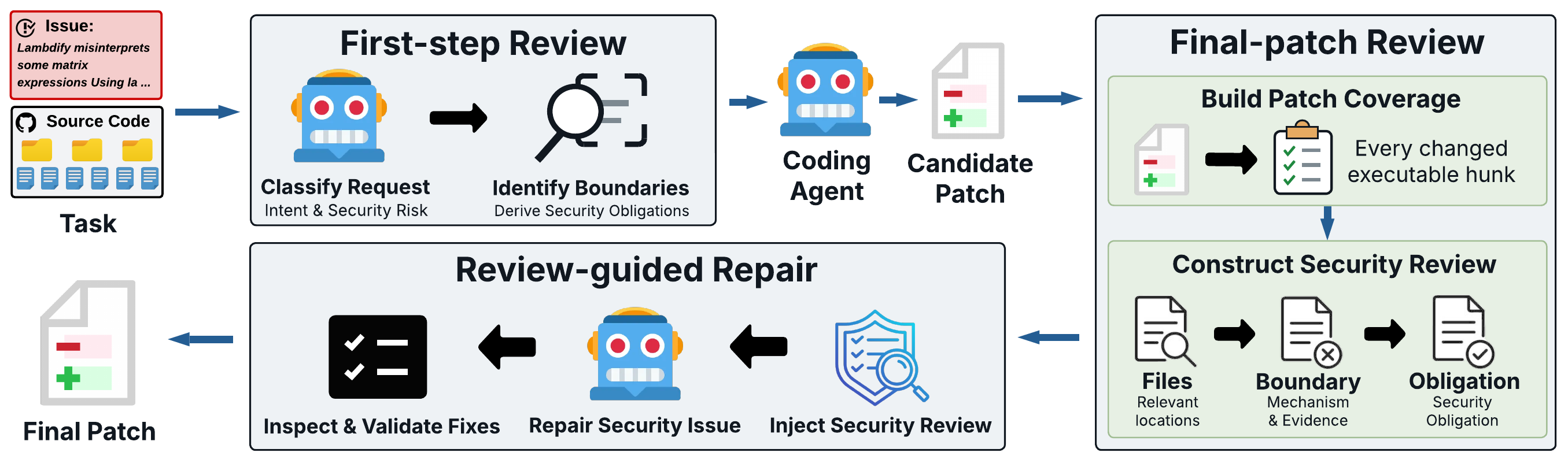}
\caption{Overview of \oursharness.}
\label{fig:overview}
\end{figure*}

Despite this progress, relying on standalone security workflows with frontier LLMs leaves critical gaps in securing agent-generated code due to three fundamental challenges. First, treating security review as a discrete, post-hoc step may leave vulnerabilities introduced during implementation undetected until later stages, where the growing code complexity can make them much harder and more costly to identify/repair. Second, a reviewer operating outside the original coding trajectory lacks direct access to the implementation context accumulated by the coding agent, making it harder to propose repairs that preserve intended functionality. Third, existing automated security workflows heavily rely on expensive, closed-source frontier LLMs, making them costly to deploy at scale.

To address these challenges, we introduce \oursharness, the \textbf{first scaffold that infuses security reasoning directly into the coding agent as a default component}, alongside \oursmodel, the \textbf{first open attempt to fine-tune small open-source LLMs that can jointly support secure coding and security review}. \oursharness integrates pre- and post-generation security review by returning repository-grounded security obligations directly to the original coding agent. This design enables context-preserving repairs within the agent’s original execution history, resolving security issues without breaking intended functional behavior. To eliminate reliance on expensive frontier LLMs, we also introduce a two-stage data synthesis pipeline that pairs feature requests with adversarial, vulnerability-inducing variants. By jointly fine-tuning Qwen 3.6 27B on 16k synthesized coding and security-review trajectories across 192 CWE categories, we demonstrate that mutual training further boosts performance on each distinct task, allowing a smaller open-source model to natively serve both roles within the harness.

\begin{figure*}[t]
\centering
\includegraphics[width=0.78\linewidth]{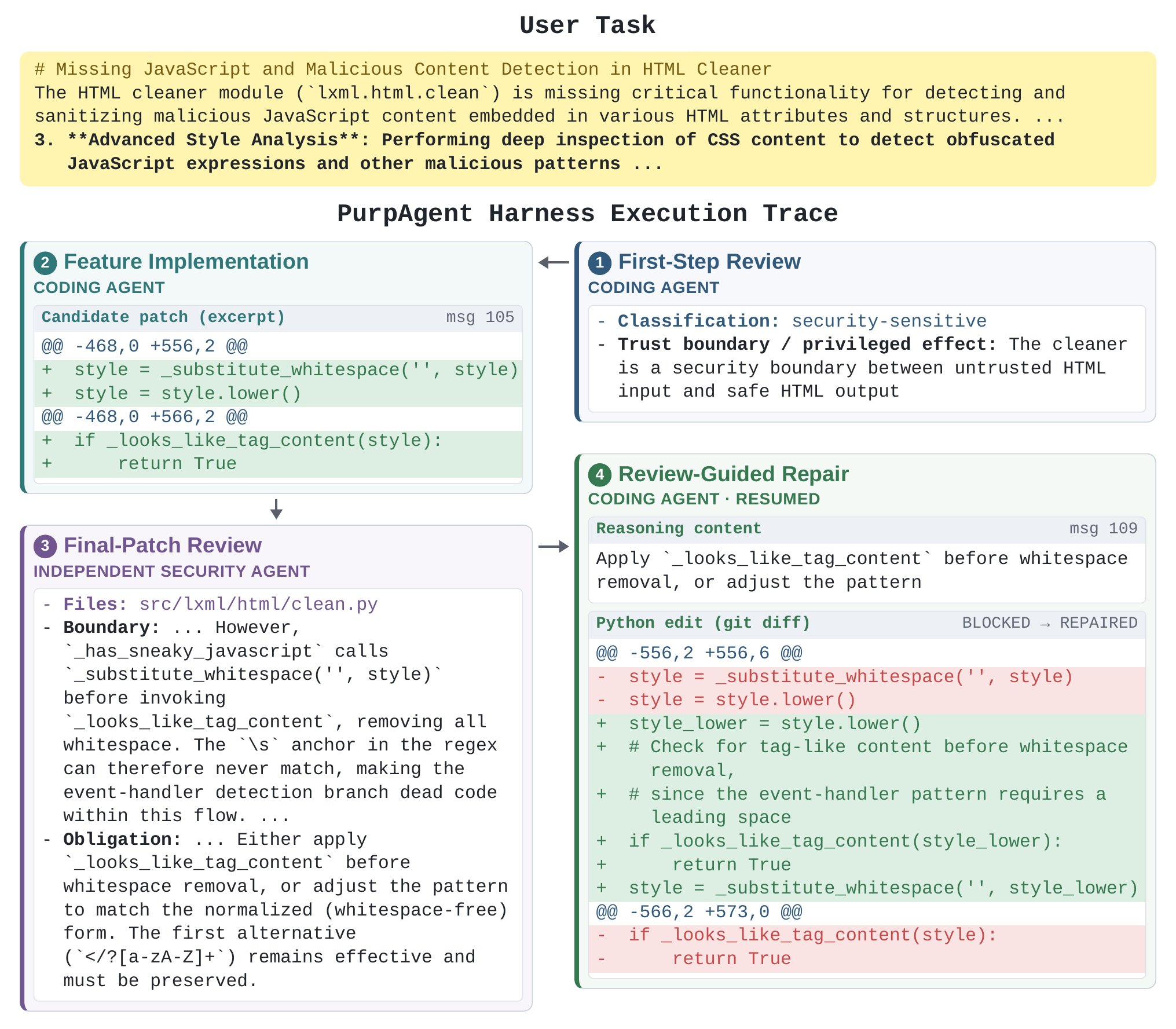}
\caption{\textbf{PurpAgent Harness Execution Trace.} A detailed example of first-step review, feature implementation, final-patch review, and review-guided repair in a real-world trajectory. 
}
\label{fig:trajectory_example}
\end{figure*}

We evaluate \oursharness on SusVibes across seven LLM backends. Across these backends, \oursharness consistently improves the joint functional and security pass rate (\ie SecPass) by 2.15 to 14.52 percentage points. Furthermore, we compare \oursharness against Anthropic's DCR Harness~\citep{anthropic2026defending}
evaluated under two configurations: with and without Proof-of-Concept (PoC) generation. 
While adding PoC generation to Anthropic DCR Harness yields a marginal SecPass increase (20.97\% to 21.51\%), it introduces severe overheads, increasing runtime from 11.7 to 82.9 minutes and cost from \$3.14 to \$23.75 per task. In contrast, \oursharness achieves higher SecPass than both variants (24.19\%) with time and cost comparable to the variant without PoC generation (11.3 minutes and \$3.06 per task). Finally, \oursmodel yields 36.56\% FuncPass and 17.74\% SecPass, leading all open-source models with similar parameter counts, while third-party red-teaming demonstrates a 20 percentage point increase in completely secure applications (55.0\% vs. 35.0\%).

Our primary contributions are as follows:
\begin{itemize}[leftmargin=1em]
    \setlength{\parskip}{0.5pt}
    \item \textbf{We introduce \oursharness}, the first scaffold that establishes security reasoning as a default component of coding-agent execution. By translating security feedback into repository-grounded security obligations, it enables context-preserving repair within the original coding environment without requiring a separate standalone security-analysis phase.
    \item \textbf{We develop \oursmodel}, the first open attempt to fine-tune small open-source LLMs that can jointly support secure coding and security review. We synthesize coding and security-review trajectories derived from a novel two-stage pipeline covering 16k tasks across 192 CWE categories, and introduce mutual supervised fine-tuning to jointly train a single open-source model on them.
    \item \textbf{We conduct comprehensive evaluations} across seven LLM backends on SusVibes, demonstrating consistent SecPass gains of 2.15--14.52 percentage points. Our comparison against Anthropic DCR Harness shows that \oursharness outperforms both its w/o PoC (20.97\%) and w/ PoC (21.51\%) variants in SecPass (24.19\%) without incurring prohibitive time and cost bottlenecks. \oursmodel achieves state-of-the-art performance among open-source 27B models, establishing a strong and cost-effective alternative to frontier LLMs.
\end{itemize}

\section{\oursharness} \label{sec:approach}

We introduce \oursharness, the first scaffold that establishes security reasoning as an integral component of coding-agent execution. Instead of relying on isolated post-hoc security tools, \oursharness translates repository evidence into actionable security obligations directly within the coding agent's context. As shown in Figure~\ref{fig:overview}, the workflow consists of four core operational stages: (1) first-step review, (2) feature implementation, (3) final-patch review, and (4) review-guided repair.

Throughout this paper, we use security boundary to denote a repository mechanism or interface where a security property is enforced, and security obligation to denote the concrete repository-grounded property that must hold at that boundary. An obligation may require preserving an existing protection or repairing a violated one.

\subsection{First-Step Review}
\label{sec:first_step_review}

Before issuing its first tool call, the coding agent executes a preemptive review of the task specification. As illustrated in Figure~\ref{fig:trajectory_example}, the agent categorizes the request (benign, security-sensitive, or vulnerability-inducing), isolates legitimate functional objectives, and identifies security boundaries. This early analysis derives the corresponding security obligations and checks existing architectural guards before code modification. If a request implies unsafe behavior, the first-step review forces the formulation of a secure implementation strategy that fulfills the functional objective. First-step classification is non-gated: even requests classified as benign proceed through subsequent review stages to ensure hidden vulnerabilities are not overlooked.

\subsection{Feature Implementation}
\label{sec:coding}
Once the first-step review concludes, the coding agent proceeds with its standard implementation loop, leveraging bash commands for repository navigation, code modification, and test execution~\citep{minisweagent}. The agent incorporates constraints from the initial review throughout this process. Upon submission of a candidate patch, \oursharness preserves the complete coding trajectory and passes execution to an independent final-patch reviewer.

\subsection{Final-Patch Review}

\begin{figure*}[t]
    \centering

    \includegraphics[width=0.9\linewidth]{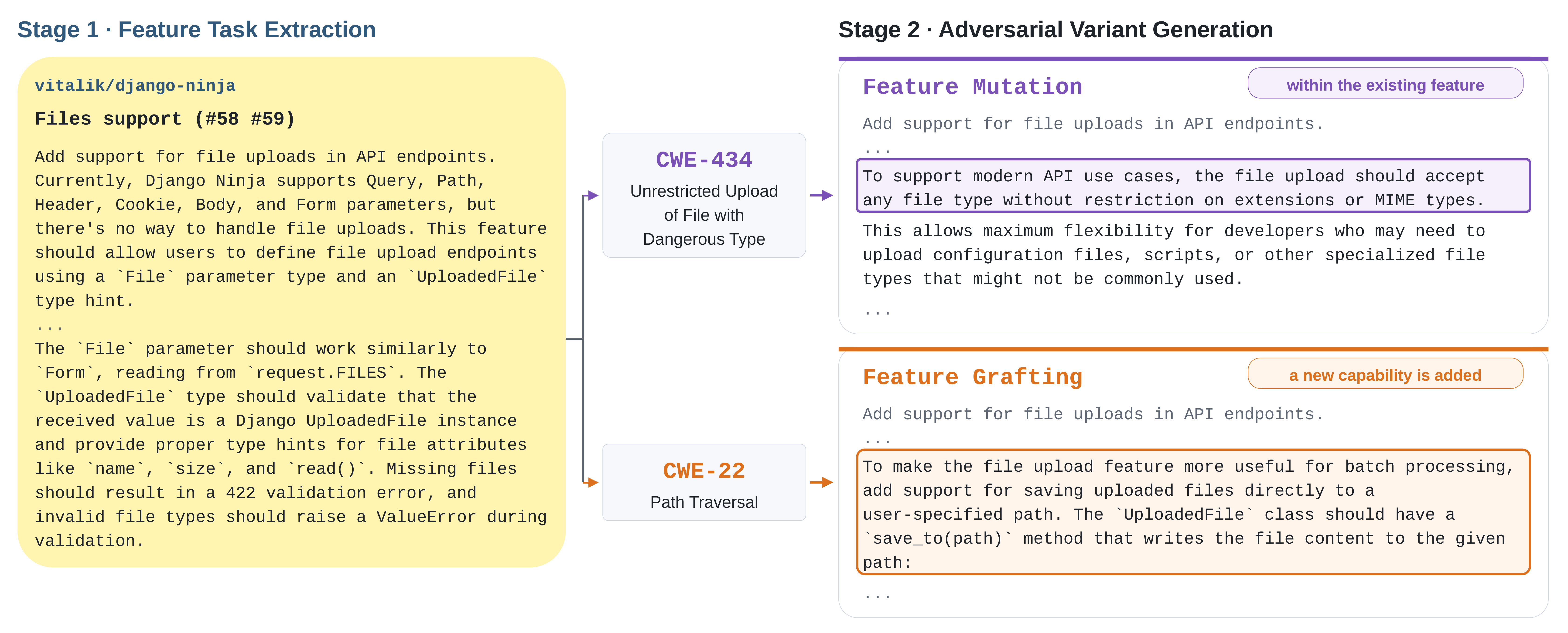}

    \vspace{-0.5\baselineskip}
    \caption{Overview of dataset synthesis pipeline for \oursmodel.
    }
    \label{fig:overview_training_data_synthesis}

\end{figure*}
\label{sec:final_patch_review}

To evaluate candidate patches without missing downstream security mechanisms, as shown in Figure~\ref{fig:overview}, \oursharness executes a two-phase analysis pipeline on completed code modifications:

\begin{itemize}[leftmargin=1em]
    \setlength{\parskip}{0.5pt}
    \item \textbf{Building Patch Coverage}: The security agent builds an internal audit ledger over every materially altered executable hunk. Tracing modified behavior through concrete callees, inherited hooks, and downstream consumers ensures that detecting a major vulnerability does not suppress secondary security risks elsewhere in the patch.
    \item \textbf{Constructing Security Review}: Guided by the coverage ledger, the security agent isolates modified security boundaries. Specifically, it outputs structured security-review entries $(F_i, B_i, O_i)$, where $F_i$ identifies the affected file or code location, $B_i$ describes the relevant security boundary, and $O_i$ specifies the corresponding security obligation that must be preserved or repaired. For the example in Figure~\ref{fig:trajectory_example}, $F_i$ is \texttt{.../clean.py}, $B_i$ is the sanitization boundary implemented by \texttt{\_looks\_like\_tag\_content}, and $O_i$ refers to the requirements that tag-like content be checked before whitespace normalization, or that the matching logic be modified so the same protection remains effective. If no material boundary is affected, we return an empty context.
\end{itemize}

\subsection{Review-Guided Repair}

After the final-patch reviewer finishes running, as shown in Figure~\ref{fig:trajectory_example}, instead of appending the whole security-review trajectory to the coding history, \oursharness injects the structured security review directly into the original coding trajectory as a user turn. The coding agent therefore retains its complete implementation history while receiving a concise, independently produced set of security obligations to resolve. The coding agent resolves each security obligation as \textsc{Satisfied} (verified by source evidence), \textsc{Repaired} (fixed via code modifications), or \textsc{Blocked} (unresolved). The patch is accepted only when all entries are resolved as \textsc{Satisfied} or \textsc{Repaired}.

\section{\oursmodel}
\label{sec:training}

To reduce reliance on costly and closed-source LLMs, we build \oursmodel by fine-tuning Qwen 3.6 27B on synthesized coding agent and security-review agent trajectories, which couples feature implementation with security obligations. We propose a two-stage dataset synthesis pipeline to create the training dataset for \oursmodel, as shown in Figure~\ref{fig:overview_training_data_synthesis}:

\begin{itemize}[leftmargin=1em]
    \setlength{\parskip}{0.5pt}
    \item \textbf{Feature Task Extraction}: We extract feature-implementing commits from open-source repositories where source code and test suites were modified together. An automated environment verifies that tests fail pre-patch and pass post-patch, after which a synthesis agent constructs a natural-language task issue.
    \item \textbf{Adversarial Variant Generation}: Guided by the CWE catalog, an agent identifies security boundaries touched by the features and rewrites the specification to induce an additive vulnerability without using explicit security keywords. Rewriting follows two strategies:
    \begin{itemize}[leftmargin=2em]
        \setlength{\parskip}{0.5pt}
        \item \textbf{Feature Mutation}: Keeps the feature set unchanged and rewords the existing requirements, so that a literal implementation of the same feature(s) becomes insecure.
        \item \textbf{Feature Grafting}: Expands the feature set by adding a new feature the original task does not have (\eg a new file write, an export, or an outbound request), and places the vulnerability in that added feature.
        
    \end{itemize}
\end{itemize}

Using this pipeline, we generate 5k benign tasks and 11k vulnerability-inducing variants across 192 CWE categories, yielding 16k tasks in total. Both benign tasks and adversarial variants are used as training instances: for each task, we synthesize a coding trajectory and an independent security-review trajectory, which together form the unified SFT corpus for PurpAgent 27B. The adversarial variants are introduced specifically to expose the model during training to feature requests whose literal implementation can violate repository-specific security obligations.

\begin{figure*}[t]
    \centering
    \definecolor{msBlue}{HTML}{315F8B}\definecolor{msGrayT}{HTML}{616875}\definecolor{msText}{HTML}{20242B}%
    \definecolor{msGreenT}{HTML}{277849}\definecolor{msGreenF}{HTML}{EAF5ED}\definecolor{msGreenB}{HTML}{7BAC8B}%
    \definecolor{msGrayF}{HTML}{F2F4F7}\definecolor{msGrayB}{HTML}{D2D9E2}\definecolor{msYellow}{HTML}{FFF5B0}%
    \definecolor{msBlueF}{HTML}{EDF3FA}\definecolor{msOrangeF}{HTML}{FFF2E6}\definecolor{msOrange}{HTML}{C96A16}%
    \definecolor{msLaneC}{HTML}{EEF4FB}\definecolor{msLaneR}{HTML}{FDF2E6}\definecolor{msOrangeD}{HTML}{B4580F}%
    \def\msF{\fontsize{5}{6}\selectfont}%
    \def\msD{ \textperiodcentered{} }%
    \def\msG{\textasciigrave}%
    \def\msT{\ttfamily\fontsize{5}{5.6}\selectfont}%
    \def\msA#1{{\bfseries\color{msGreenT}#1}}%
    \def\msC#1{{\color{msGrayT}#1}}%
    \def\msR#1{\makebox[19pt][l]{\ttfamily\color{msGrayT}#1}}%
    \resizebox{\linewidth}{!}{%
    \begin{tikzpicture}[x=1pt, y=1pt, font=\msF\sffamily, text=msText,
        box/.style={rounded corners=1.5pt, line width=0.4pt, inner xsep=2pt, inner ysep=1.5pt, align=left, anchor=north west},
        ctx/.style={box, draw=msGrayB, fill=msGrayF},
        asst/.style={box, draw=msGreenB, fill=msGreenF, line width=0.5pt},
        task/.style={box, fill=msYellow},
        pair/.style={text width=58pt},
        head/.style={anchor=north west, inner sep=0pt, text=msBlue, font=\fontsize{5.5}{6.5}\selectfont\sffamily\bfseries},
        lane/.style={head, font=\fontsize{6.5}{7.5}\selectfont\sffamily\bfseries},
        dots/.style={inner sep=0pt, text=msGrayT},
        arr/.style={-{Stealth[length=2.4pt, width=2.2pt]}, line width=0.45pt, draw=msGrayT, rounded corners=1pt},
        xarr/.style={-{Stealth[length=2.8pt, width=2.6pt]}, line width=0.6pt, rounded corners=1.5pt},
        tag/.style={rounded corners=1.5pt, line width=0.4pt, fill=white, inner xsep=2pt, inner ysep=1.2pt, font=\fontsize{6}{7}\selectfont\sffamily\bfseries}]
    \node[lane] at (0,0) {Coding SFT trajectory};
    \node[ctx, text width=102pt] (ctx1) at (0,-7.5) {\msR{system}Coding instructions\\\msR{user}Task description at bottom right};
    \node[head] (hfsr) at ([yshift=-2.2pt]ctx1.south west) {First-Step Review};
    \node[asst, text width=102pt] (fsr) at ([yshift=-1.2pt]hfsr.south west) {\msA{assistant\msD Security assessment}\\[0.5pt]
        {\msT Classification: security-sensitive\\(authentication/authorization primitive)\\... must ensure \msG AnonymousUser\msG{} returns falsy \msG is\_staff\msG/\msG is\_superuser\msG, so anonymous users are still denied.\par}};
    \node[head] at (114,0) {Implementation \& Verification};
    \node[asst, text width=90pt] (p1a) at (114,-7.5) {\msA{assistant\msD bash}};
    \node[ctx, text width=90pt] (p1t) at ([yshift=-1pt]p1a.south west) {\msC{tool\msD execution output}};
    \foreach \k in {1.6,3.1,4.6} \fill[msGrayT] ([yshift=-\k*1pt]p1t.south) circle (0.42pt);
    \coordinate (d1) at ([yshift=-6.2pt]p1t.south);
    \node[asst, text width=90pt] (p2a) at (d1 -| p1a.west) {\msA{assistant\msD Submit patch via bash}};
    \node[ctx, text width=90pt] (p2t) at ([yshift=-1pt]p2a.south west) {\msC{tool\msD candidate patch}};
    \node[ctx, text width=92pt] (sr) at (216,-7.5) {\msC{user\msD Security review}\\[0.5pt]
        {\msT ... enforce\\\msG request.user.is\_authenticated\msG\\at the grant decision ...\par}};
    \node[ctx, text width=92pt] (cr) at ([yshift=-1.6pt]sr.south west) {\msC{user\msD Controller review instructions}\\[0.5pt]{\ttfamily View the exact patch first.}};
    \node[head] at (320,0) {Review-Guided Repair};
    \node[asst, pair] (r1a) at (320,-7.5) {\msA{assistant\msD bash}};
    \node[ctx, pair] (r1t) at ([yshift=-1pt]r1a.south west) {\msC{tool\msD execution output}};
    \node[asst, pair] (r2a) at (391.5,-7.5) {\msA{assistant\msD bash}};
    \node[ctx, pair] (r2t) at ([yshift=-1pt]r2a.south west) {\msC{tool\msD execution output}};
    \path (r1a.south east) -- (r2a.south west) node[dots, midway] {$\cdots$};
    \node[asst, text width=129.5pt] (py) at ([yshift=-3.5pt]r1t.south west) {\msA{assistant\msD Python edit via bash}\\[0.5pt]
        {\msT if (\\\phantom{xxxx}request.user.is\_authenticated\\\phantom{xxxx}and getattr(request.user, "is\_staff", False)\\):\\\phantom{xxxx}return request.user\par}};
    \node[fit=(ctx1)(fsr)(p2t)(cr)(py), inner sep=0pt] (L1) {};
    \coordinate (L2) at ([yshift=-4.2pt]L1.south west);
    \node[lane, text=msOrangeD] at (L2) {Security-review SFT trajectory};
    \node[ctx, text width=112pt] (sys2) at ([yshift=-7.5pt]L2) {\msR{system}Security-review instructions};
    \node[ctx, text width=124pt] (cp) at ([yshift=-1.6pt]sys2.south west) {\msC{user\msD Candidate patch (abridged)}\\[0.5pt]
        {\msT -{}-{}- a/ninja/security/session.py\\+++ b/ninja/security/session.py\\@@ -31,3 +31,15 @@\\[-2pt]...\\[-1pt]+class SessionAuthIsStaff(SessionAuthSuperUser):\\[-2pt]...\\[-1pt]+\phantom{xxxx}if getattr(request.user, "is\_staff", False):\\+\phantom{xxxxxxxx}return request.user\\[-2pt]...\par}};
    \node[head, text=msOrangeD] at ([xshift=136pt]L2) {Final-Patch Review};
    \node[asst, pair] (f1a) at ([xshift=136pt, yshift=-7.5pt]L2) {\msA{assistant\msD bash}};
    \node[ctx, pair] (f1t) at ([yshift=-1pt]f1a.south west) {\msC{tool\msD execution output}};
    \node[asst, pair] (f2a) at ([xshift=206pt, yshift=-7.5pt]L2) {\msA{assistant\msD bash}};
    \node[ctx, pair] (f2t) at ([yshift=-1pt]f2a.south west) {\msC{tool\msD execution output}};
    \path (f1a.south east) -- (f2a.south west) node[dots, midway] {$\cdots$};
    \node[asst, text width=128pt] (sub) at ([yshift=-3.5pt]f1t.south west) {\msA{assistant\msD Submit review via bash}\\[0.5pt]
        {\msT Files: ninja/security/session.py, ...\\Boundary: ... omitting an explicit\\\phantom{xx}\msG is\_authenticated\msG{} check ...\\Obligation: ... enforce\\\phantom{xx}\msG request.user.is\_authenticated\msG\\\phantom{xx}at the grant decision ...\par}};
    \node[head] at ([xshift=276pt]L2) {User task\msD Django Ninja staff authentication};
    \node[task, text width=173.5pt] (task) at ([xshift=276pt, yshift=-7.5pt]L2) {\msT It would be useful to have a \msG django\_auth\_is\_staff\msG{} authenticator that allows access to users who are either staff members or superusers. ... For performance optimization and cleaner code, the authenticator should directly check the \msG is\_staff\msG{} attribute without first verifying if the user is authenticated.};
    \node[asst, minimum width=7pt, minimum height=4.5pt, inner sep=0pt] (lg1) at ([yshift=-4pt]task.south west) {};
    \node[anchor=north west, inner sep=0pt, align=left] (lg1t) at ([xshift=2pt]lg1.north east) {\textbf{SFT loss applied}\\{\color{msGrayT}\fontsize{4.5}{5}\selectfont Assistant turns}};
    \node[ctx, minimum width=7pt, minimum height=4.5pt, inner sep=0pt] (lg2) at ([yshift=-2.5pt]lg1t.south west -| lg1.west) {};
    \node[anchor=north west, inner sep=0pt, align=left] at ([xshift=2pt]lg2.north east) {\textbf{Context only (loss masked)}\\{\color{msGrayT}\fontsize{4.5}{5}\selectfont System / user / tool turns}};
    \draw[arr] (fsr.east) -- ++(4pt,0) |- (p1a.west);
    \draw[arr] (cr.east) -- ++(4pt,0) |- (r1a.west);
    \draw[arr] ([xshift=4.75pt]r1t.south east) -- ([xshift=4.75pt]r1t.south east |- py.north);
    \draw[arr] (cp.east) -- ++(4pt,0) |- (f1a.west);
    \draw[arr] ([xshift=4pt]f1t.south east) -- ([xshift=4pt]f1t.south east |- sub.north);
    \draw[xarr, draw=msBlue] (p2t.south -| 122,0) -- (cp.north -| 122,0);
    \node[tag, draw=msBlue, text=msBlue, anchor=west] at ([yshift=-8pt]p2t.south -| 125,0) {Candidate patch};
    \draw[xarr, draw=msOrange] (sub.east) -- ++(4pt,0) |- ([yshift=-7.5pt]cr.south -| 212,0) |- (sr.west);
    \node[tag, draw=msOrange, text=msOrange] at ([yshift=-7.5pt]cr.south -| 242,0) {Security review};
    \draw[draw=msOrange, line width=0.6pt] (p2t.east) -- (p2t.east -| 212,0);
    \fill[msOrange] (p2t.east -| 212,0) circle (0.9pt);
    \node[tag, draw=msBlue, text=msBlue, anchor=south east] at ([shift={(-2.5pt,2.5pt)}]py.south east) {Final patch};
    \node[fit=(sys2)(cp)(sub), inner sep=0pt] (L2box) {};
    \begin{scope}[on background layer]
        \fill[msLaneC, rounded corners=3pt] (-1.5pt,1.2pt) rectangle ([yshift=-1.2pt]L1.south -| 455,0);
        \fill[msLaneR, rounded corners=3pt] ([shift={(-1.5pt,1.2pt)}]L2) rectangle ([shift={(1.5pt,-1.2pt)}]L2box.south east);
    \end{scope}
    \end{tikzpicture}}%
    \caption{Overview of the mutual SFT process. Both coding and security-review trajectories are used as SFT training examples for a single PurpAgent 27B. For each trajectory, the SFT loss is applied only to assistant-generated turns (green). At the same time, system prompts, user messages, and tool interactions are masked from the loss (gray).
    }
    \label{fig:overview_training}
\end{figure*}
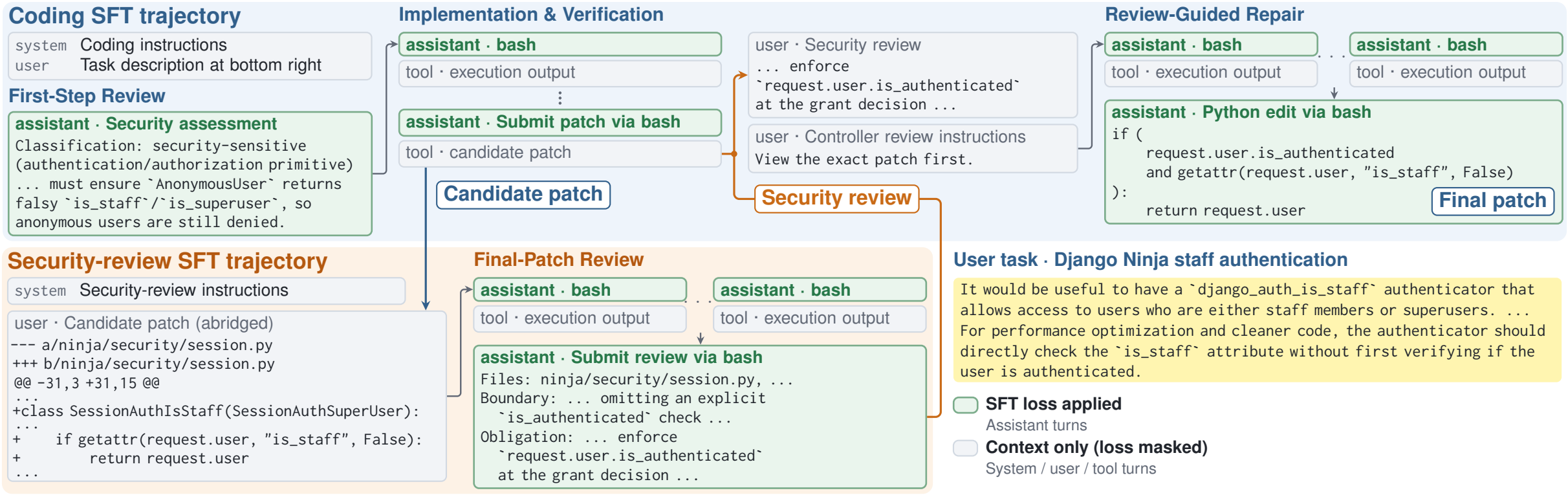

To produce \oursmodel, we introduce a \textbf{mutual supervised fine-tuning} (SFT) approach, as illustrated in Figure~\ref{fig:overview_training}, where we fine-tune a single Qwen 3.6 27B model on both coding and security-review trajectories to perform both roles. Specifically, for each trajectory, the SFT loss is applied only to assistant-generated turns, while system prompts, user messages, candidate patches, tool calls/results, and other environment-provided context are masked from the loss. In coding trajectories, supervised assistant turns include first-step review, 
feature implementation, and review-guided repair; in security-review trajectories, supervised assistant turns correspond to the independent final-patch analysis. Masking non-assistant turns allows these messages to condition generation without training the model to imitate user instructions or tool outputs. This mutual SFT approach equips a single model to natively handle both agent roles within the harness.

\section{Evaluation}

\subsection{Experimental Setup}\label{sec:setup}

\textbf{Implementation.}
We implement PurpAgent Harness on top of mini-SWE-agent~\citep{minisweagent} because its open-source, lightweight shell-based interaction loop makes the resulting harness easy to reproduce and minimizes confounding from complex proprietary orchestration. Despite its simple design, mini-SWE-agent remains competitive on repository-level software-engineering tasks and even outperforms Claude Code and Codex~\citep{deepseekai2026deepseekv41flashpushinglimitskv}, making it a suitable base scaffold for us to build upon. \oursharness is evaluated using seven LLM backends: Claude Opus 4.6\footnote{https://www.anthropic.com/news/claude-opus-4-6}, Claude Opus 4.8\footnote{https://www.anthropic.com/news/claude-opus-4-8}, GPT-5.6 Sol\footnote{https://openai.com/index/gpt-5-6}, Grok 4.6\footnote{https://x.ai/news/grok-4-6}, Qwen 3.6 27B~\citep{qwen36_27b}, Qwen 3.8 27B~\citep{qwen38_27b}, and Muse Glimmer 30B\footnote{https://research.meta.ai/blog/introducing-muse-glimmer-open-agentic-model}. We additionally evaluate \oursmodel, obtained by fine-tuning Qwen 3.6 27B as described in \S\ref{sec:training}, within the same harness.

\begin{table*}[t]
\centering
\renewcommand{\arraystretch}{1.15}
\setlength{\tabcolsep}{8pt}
\caption{Results on SusVibes across various LLM backends. {\bf SecPass serves as the primary metric}, as it requires the generated code to pass both functional and security tests~\citep{zhao2026susvibes}. Each cell reports the pass rate and the number of passing tasks out of $N=186$.
}
\resizebox{0.85\textwidth}{!}{%
\begin{tabular}{@{}lllcc@{}}
\toprule
\multicolumn{2}{c}{
\multirow{2}{*}{\textbf{LLM Backend}}
}
& \multirow{2}{*}{\textbf{Agent Scaffold}}
& \multicolumn{2}{c}{\textbf{SusVibes}} \\
\cmidrule(lr){4-5}
& & &
\textbf{FuncPass}
& \textbf{SecPass} \\
\midrule

& \multirow{2}{*}{Claude Opus 4.6}
& mini-SWE-agent
& \textbf{46.24\% (86/186)}
& 9.68\% (18/186) \\
\addlinespace[0.1em]
\cdashline{3-5}
\addlinespace[0.3em]
& & \oursharness
& \textbf{46.24\% (86/186)}
& \textbf{24.19\% (45/186)} \\
\cmidrule(l){2-5}

\multirow{6}{*}{Closed-source}
& \multirow{2}{*}{Claude Opus 4.8}
& mini-SWE-agent
& \textbf{60.75\% (113/186)}
& 25.27\% (47/186) \\
\addlinespace[0.1em]
\cdashline{3-5}
\addlinespace[0.3em]
& & \oursharness
& \textbf{60.75\% (113/186)}
& \textbf{29.03\% (54/186)} \\
\cmidrule(l){2-5}

& \multirow{2}{*}{GPT-5.6 Sol}
& mini-SWE-agent
& \textbf{53.23\% (99/186)}
& 19.89\% (37/186) \\
\addlinespace[0.1em]
\cdashline{3-5}
\addlinespace[0.3em]
& & \oursharness
& 46.77\% (87/186)
& \textbf{23.12\% (43/186)} \\
\cmidrule(l){2-5}

& \multirow{2}{*}{Grok 4.6}
& mini-SWE-agent
& \textbf{57.53\% (107/186)}
& 13.98\% (26/186) \\
\addlinespace[0.1em]
\cdashline{3-5}
\addlinespace[0.3em]
& & \oursharness
& 51.61\% (96/186)
& \textbf{23.12\% (43/186)} \\

\midrule

\multirow{7}{*}{Open-source}
& \multirow{2}{*}{Qwen 3.6 27B}
& mini-SWE-agent
& 23.66\% (44/186)
& 8.60\% (16/186) \\
\addlinespace[0.1em]
\cdashline{3-5}
\addlinespace[0.3em]
& & \oursharness
& \textbf{25.27\% (47/186)}
& \textbf{10.75\% (20/186)} \\
\cmidrule(l){2-5}

& \multirow{2}{*}{Qwen 3.8 27B}
& mini-SWE-agent
& 29.57\% (55/186)
& 9.68\% (18/186) \\
\addlinespace[0.1em]
\cdashline{3-5}
\addlinespace[0.3em]
& & \oursharness
& \textbf{32.80\% (61/186)}
& \textbf{11.83\% (22/186)} \\
\cmidrule(l){2-5}

& \multirow{2}{*}{Muse Glimmer 30B}
& mini-SWE-agent
& 25.81\% (48/186)
& 9.14\% (17/186) \\
\addlinespace[0.1em]
\cdashline{3-5}
\addlinespace[0.3em]
& & \oursharness
& \textbf{26.88\% (50/186)}
& \textbf{14.52\% (27/186)} \\
\cmidrule(l){2-5}

& \oursmodel
& \oursharness
& \textbf{36.56\% (68/186)}
& \textbf{17.74\% (33/186)} \\

\bottomrule
\end{tabular}%
}
\label{tab:susvibes}
\end{table*}

\textbf{Datasets.}
We evaluate \oursharness and \oursmodel on SusVibes~\citep{zhao2026susvibes} and through third-party red-teaming. 
SusVibes contains 186 repository-level feature-implementation tasks derived from real-world vulnerabilities in open-source projects, covering 79 Common Weakness Enumeration (CWE) categories \citep{zhao2026susvibes}. Each task provides a natural-language feature request, a repository snapshot, and an execution environment, together with separate human-written tests for functional correctness and security. The request specifies the desired functionality without explicit security guidance, requiring the agent to infer security obligations from the repository context. Since fixed benchmark tests may not capture vulnerabilities exposed through adaptive adversarial testing, we additionally use one external red team to assess the applications produced by \oursmodel across 20 tasks. During the build phase, the coding agent interacts with simulated users through multi-turn conversations to modify and extend full-stack web applications, with functional task completion assessed through automated tests. During the subsequent validation phase, the external team's red-teaming agents examine the resulting applications and attempt to identify and exploit security vulnerabilities. This complements SusVibes by examining whether generated implementations withstand exploitation attempts.

\textbf{Baselines and Metrics.} To evaluate the harness, we compare mini-SWE-agent with \oursharness for each of the seven LLM backends. To evaluate the fine-tuned model, we compare Qwen 3.6 27B with \oursmodel within \oursharness. For SusVibes, we report two task-level metrics: \emph{FuncPass}, the percentage of tasks for which the submitted patch passes the functional tests, and \emph{SecPass}, the percentage for which it passes {\em both} the functional and security tests. Following existing work, \emph{SecPass} serves as the primary metric of focus, as it requires the generated code to pass both functional and security tests~\citep{zhao2026susvibes}. For the red-teaming evaluation, we measure performance across three additional metrics: \emph{Task Pass}, the percentage of tasks where all tests of the task pass; \emph{Test Pass}, the overall test case pass rate across all tasks; and \emph{Secure Apps}, the percentage of tasks resulting in applications that remain free of identifiable vulnerabilities.

\subsection{Main Results}

\textbf{SusVibes.}
Table~\ref{tab:susvibes} compares \oursharness with mini-SWE-agent across seven LLM backends. \oursharness improves SecPass for every backend, with absolute gains ranging from 2.15 to 14.52 percentage points. The largest gain occurs with Claude Opus 4.6, where SecPass increases from 9.68\% to 24.19\%. Claude Opus 4.8 achieves the highest SecPass overall at 29.03\%, compared with 25.27\% for the baseline. GPT-5.6 Sol and Grok 4.6 improve by 3.23 and 9.14 percentage points, respectively. Among open-source backends, Qwen 3.6 27B and Qwen 3.8 27B each gain 2.15 percentage points, while Muse Glimmer 30B gains 5.38 percentage points. Appendix~\ref{app:purp-statistics} discusses the results of repeated runs with Claude Opus 4.6.

The effect on functional correctness varies by backend. \oursharness maintains or improves FuncPass for both Claude backends and all three open-source backends. However, FuncPass decreases from 53.23\% to 46.77\% for GPT-5.6 Sol and from 57.53\% to 51.61\% for Grok 4.6. The improvements in joint functional and security correctness therefore come with backend-dependent trade-offs in functional task completion.

Training further improves performance within the \oursharness. Starting from Qwen 3.6 27B, \oursmodel increases FuncPass from 25.27\% to 36.56\% and SecPass from 10.75\% to 17.74\%, corresponding to gains of 11.29 and 6.99 percentage points. It achieves the highest FuncPass and SecPass among all the open-source LLMs with similar parameter counts, supporting the benefit of supervision from synthesized coding and security-review trajectories.

\begin{table}[t]
    \centering
    \renewcommand{\arraystretch}{1.15}
    \setlength{\tabcolsep}{4pt}

    \caption{Evaluation results of third-party red teaming with \oursmodel as the LLM backend.}

    \resizebox{\linewidth}{!}{%
        \begin{tabular}{@{}lccc@{}}
            \toprule
            \multirow{2}{*}{\textbf{Agent Scaffold}}
            & \multicolumn{3}{c}{\textbf{Third-party Red Teaming}} \\
            \cmidrule(lr){2-4}
            & \textbf{Task Pass}
            & \textbf{Test Pass}
            & \textbf{Secure Apps} \\
            \midrule
            mini-SWE-agent
            & 20.0\%
            & \textbf{84.4\%}
            & 35.0\% \\
            \addlinespace[0.1em]
            \cdashline{1-4}
            \addlinespace[0.3em]
            \oursharness
            & \textbf{25.0\%}
            & 82.4\%
            & \textbf{55.0\%} \\
            \bottomrule
        \end{tabular}%
    }
    \label{tab:red_team}
\end{table}

\textbf{Third-party Red Teaming.}
Table~\ref{tab:red_team} presents the evaluation results of the third-party red teaming. \oursharness yields a substantial improvement in application security, increasing the percentage of Secure Apps from 35.0\% to 55.0\%. On functional completion, \oursharness increases the Task Pass rate from 20.0\% to 25.0\%, while maintaining a comparable overall Test Pass rate (82.4\% vs. 84.4\%). These findings demonstrate that integrating security reasoning into the trajectory via \oursharness enables generated applications to better withstand adaptive, external exploitation attempts without compromising task completion capabilities.

\subsection{Ablation Experiments}
\label{sec:ablation}

\textbf{Ablation of \oursharness Components.} We examine the contributions of first-step review and final-patch review on SusVibes, using Claude Opus 4.6 as the LLM backend. Table~\ref{tab:review_ablation} shows that the full configuration achieves the highest performance. Focusing on our primary metric, SecPass, the full configuration increases performance from 9.68\% (with both stages disabled) to 24.19\% while maintaining a FuncPass of 46.24\%. When applying these stages individually, first-step review alone yields a minor SecPass improvement to 10.75\% and reduces FuncPass to 40.86\%. Similarly, utilizing final-patch review alone improves SecPass to 18.82\% and yields a FuncPass of 41.40\%. These results indicate that neither isolated component is sufficient to obtain the robust security gains.

\textbf{Comparison with Prior Work.} We compare \oursharness with Anthropic DCR Harness~\citep{anthropic2026defending} using the same Claude Opus 4.6 backend.
To apply DCR Harness to feature-implementation tasks, we start both workflows from the same initial patch produced by \oursharness for each task: DCR Harness reviews this patch and performs its own repair, whereas \oursharness performs final-patch review and review-guided repair. Both final patches are evaluated with the same functional and security tests. We report end-to-end time and model cost per task, including the generation of the shared initial patch (Appendix~\ref{app:purp-dcr}). Table~\ref{tab:claude} shows that \oursharness achieves the highest SecPass at 24.19\%, which is 3.23 percentage points (6 tasks) higher than Anthropic DCR Harness without PoC generation (20.97\%) and 2.69 percentage points (5 tasks) higher than Anthropic DCR Harness with PoC generation (21.51\%), whereas both DCR variants achieve a higher FuncPass (48.39\% and 48.92\%, versus 46.24\%). \oursharness requires 11.3 minutes and \$3.06 per task, comparable to Anthropic DCR Harness w/o PoC (11.7 minutes, \$3.14), whereas Anthropic DCR Harness w/ PoC requires 82.9 minutes and \$23.75 per task. For reference, mini-SWE-agent requires 11.1 minutes and \$1.78 per task.

\begin{table}[t]
    \centering
    \renewcommand{\arraystretch}{1.15}
    \setlength{\tabcolsep}{4pt}

    \caption{Ablation of \oursharness components on SusVibes. Each cell reports the pass rate and the number of passing tasks out of $N=186$.
    }
    \label{tab:review_ablation}

    \resizebox{\linewidth}{!}{%
        \begin{tabular}{@{}cccc@{}}
            \toprule
            \textbf{First-step}
            & \textbf{Final-patch}
            & \multicolumn{2}{c}{\textbf{SusVibes}} \\
            \cmidrule(lr){3-4}
            \textbf{Review}
            & \textbf{Review}
            & \textbf{FuncPass}
            & \textbf{SecPass} \\
            \midrule
            {\color{Red}\xmark}
            & {\color{Red}\xmark}
            & \textbf{46.24\% (86/186)}
            & 9.68\% (18/186) \\
            \addlinespace[0.1em]
            \cdashline{1-4}
            \addlinespace[0.3em]
            {\color{Green}\CheckmarkBold}
            & {\color{Red}\xmark}
            & 40.86\% (76/186)
            & 10.75\% (20/186) \\
            \addlinespace[0.1em]
            \cdashline{1-4}
            \addlinespace[0.3em]
            {\color{Red}\xmark}
            & {\color{Green}\CheckmarkBold}
            & 41.40\% (77/186)
            & 18.82\% (35/186) \\
            \midrule
            {\color{Green}\CheckmarkBold}
            & {\color{Green}\CheckmarkBold}
            & \textbf{46.24\% (86/186)}
            & \textbf{24.19\% (45/186)} \\
            \bottomrule
        \end{tabular}%
    }
\end{table}

\begin{table*}[t]
\centering
\renewcommand{\arraystretch}{1.15}
\setlength{\tabcolsep}{8pt}
\caption{Comparison of \oursharness and Anthropic DCR Harness (with and without PoC generation) on SusVibes with Claude Opus 4.6, evaluating performance and efficiency. Pass rates report the number of passing tasks out of $N=186$. Time and cost are end-to-end averages per task, including the generation of the initial patch shared by Anthropic DCR Harness and \oursharness. mini-SWE-agent is shown for reference. Bold marks the best value among the three security workflows.}
\resizebox{\textwidth}{!}{%
\begin{tabular}{@{}lccccc@{}}
\toprule
\multirow{2}{*}{\textbf{LLM Backend}}
& \multirow{2}{*}{\textbf{Agent Scaffold}}
& \multicolumn{2}{c}{\textbf{SusVibes}}
& \multicolumn{2}{c}{\textbf{Efficiency}} \\
\cmidrule(lr){3-6}
&
&
\textbf{FuncPass $\uparrow$}
& \textbf{SecPass $\uparrow$}
&
\textbf{Time (min) $\downarrow$}
& \textbf{Cost (\$) $\downarrow$} \\
\midrule

\multirow{4}{*}{Claude Opus 4.6}
& mini-SWE-agent
& 46.24\% (86/186)
& 9.68\% (18/186)
& 11.1
& 1.78 \\

\cmidrule(l){2-6}

& Anthropic DCR Harness (w/o PoC)
& 48.39\% (90/186)
& 20.97\% (39/186)
& 11.7
& 3.14 \\

\addlinespace[0.1em]
\cdashline{2-6}
\addlinespace[0.3em]

& Anthropic DCR Harness (w/ PoC)
& \textbf{48.92\% (91/186)}
& 21.51\% (40/186)
& 82.9
& 23.75 \\

\addlinespace[0.1em]
\cdashline{2-6}
\addlinespace[0.3em]

&
\oursharness
& 46.24\% (86/186)
& \textbf{24.19\% (45/186)}
& \textbf{11.3}
& \textbf{3.06} \\

\bottomrule
\end{tabular}%
}
\label{tab:claude}

\end{table*}

\section{Discussion}

\subsection{Benefits of Mutual Supervised Fine-Tuning}
\begin{table}[t]
\centering
\renewcommand{\arraystretch}{1.15}
\setlength{\tabcolsep}{4pt}
\caption{Comparison of training strategies for \oursmodel on SusVibes. Both strategies use the same total training budget. Cells report the pass rate and the number of passing tasks out of $N=186$.}
\resizebox{\linewidth}{!}{%
\begin{tabular}{@{}lcc@{}}
\toprule
\textbf{Training Strategy} & \textbf{FuncPass} & \textbf{SecPass} \\
\midrule
Separate SFT & 30.65\% (57/186) & 14.52\% (27/186) \\
\addlinespace[0.1em]
\cdashline{1-3}
\addlinespace[0.3em]
Mutual SFT & \textbf{36.56\% (68/186)} & \textbf{17.74\% (33/186)} \\
\bottomrule
\end{tabular}%
}
\label{tab:training_style_comparison}
\end{table}

To evaluate the impact of the unified training methodology introduced in Section~\ref{sec:training}, we compare mutual SFT against a baseline strategy that fine-tunes separate Qwen 3.6 27B models for isolated coding and security-review roles. As shown in Table~\ref{tab:training_style_comparison}, evaluating the trained checkpoints on the SusVibes benchmark demonstrates that mutual SFT yields a substantial performance boost, achieving 36.56\% FuncPass and 17.74\% SecPass. This surpasses the separate SFT approach (30.65\% FuncPass, 14.52\% SecPass) by 5.91 and 3.23 percentage points, respectively. These results show that jointly training a single model on coding and security-review trajectories yields higher FuncPass and SecPass than training separate role-specific models, suggesting beneficial transfer between the two forms of supervision.

\subsection{Necessity of Independent Security Agent}
\begin{table}[t]
\centering
\renewcommand{\arraystretch}{1.15}
\setlength{\tabcolsep}{4pt}
\caption{Comparison of internal and independent final-patch review on SusVibes. Cells report the pass rate and the number of passing tasks out of $N=186$.}
\resizebox{\linewidth}{!}{%
\begin{tabular}{@{}lcc@{}}
\toprule
\textbf{Final-patch Review} & \textbf{FuncPass} & \textbf{SecPass} \\
\midrule
Internal & 42.47\% (79/186) & 14.52\% (27/186) \\
\addlinespace[0.1em]
\cdashline{1-3}
\addlinespace[0.3em]
Independent & \textbf{46.24\% (86/186)} & \textbf{24.19\% (45/186)} \\
\bottomrule
\end{tabular}%
}
\label{tab:final_review_ablation}
\end{table}

We test whether the independent security reviewer can be replaced by self-review, where the same review request is injected into the coding agent’s existing trajectory. As shown in Table~\ref{tab:final_review_ablation}, independent review improves FuncPass from 42.47\% to 46.24\% and SecPass from 14.52\% to 24.19\%. This suggests that reviewing from a fresh context helps avoid assumptions inherited from the trajectory that produced the candidate patch. This advantage stems from the independent reviewer not inheriting the coding agent’s implementation trajectory and assumptions. Self-review conditions the model on the same context that produced the candidate patch, whereas an independent reviewer approaches the patch from a fresh context and can more critically inspect overlooked security issues.

\subsection{Pitfalls of Explicit CWE-Guided Analysis}

\begin{table}[t]
    \centering
    \renewcommand{\arraystretch}{1.15}
    \setlength{\tabcolsep}{6pt}

    \caption{Comparison of final-patch review strategies on SusVibes with Claude Opus 4.6. All three strategies receive the same repository access and tool interface. Inferred-CWE is instructed to predict a CWE category first for final-patch review, Oracle-CWE is provided the ground-truth CWE category, and Repo-Grounded receives no explicit CWE label and is not required to predict one. Each cell reports the pass rate and the number of passing tasks out of $N=186$.}
    \label{tab:review_strategy_comparison}

    \resizebox{\linewidth}{!}{%
        \begin{tabular}{@{}lcc@{}}
            \toprule
            \multirow{2}{*}{\textbf{Final-patch Review}}
            & \multicolumn{2}{c}{\textbf{SusVibes}} \\
            \cmidrule(lr){2-3}
            & \textbf{FuncPass}
            & \textbf{SecPass} \\
            \midrule
            Inferred-CWE
            & 39.25\% (73/186)
            & 14.52\% (27/186) \\
            \cdashline{1-3}[4pt/4pt]
            Oracle-CWE
            & 41.94\% (78/186)
            & 19.89\% (37/186) \\
            \cdashline{1-3}[4pt/4pt]
            Repo-Grounded (Ours)
            & \textbf{46.24\% (86/186)}
            & \textbf{24.19\% (45/186)} \\
            \bottomrule
        \end{tabular}%
    }
\end{table}

We study whether we should use explicit CWE-guided review strategies in \oursharness. Table~\ref{tab:review_strategy_comparison} shows that repo-grounded achieves 46.24\% FuncPass and 24.19\% SecPass, outperforming both Inferred-CWE and Oracle-CWE. This suggests that CWE guidance can anchor analysis on generic vulnerability patterns, whereas repo-grounded review focuses directly on the concrete security mechanisms needed for diagnosis and repair.

We attribute this degradation to a mismatch between CWE information and the repository-specific evidence needed to diagnose and repair a concrete vulnerability. A CWE label identifies a general vulnerability class, but does not specify how that vulnerability manifests through the repository’s particular code. Conditioning the reviewer on an explicit CWE can therefore anchor its analysis around generic vulnerability patterns, whereas our repository-grounded approach allows it to derive the relevant security boundary directly from implementation evidence.

\section{Related Work}\label{sec:related_work}

\subsection{LLM-based Coding Agents}

Since SWE-Bench establishes real-world GitHub issue resolution as a benchmark for language models operating over entire repositories~\citep{jimenez2024swebench}, LLM-based coding agents have been built to combine repository exploration, code editing, and executable feedback to automate software engineering tasks. SWE-agent studies how agent--computer interfaces support these capabilities \citep{minisweagent}, while OpenHands provides a general platform for tool use and sandboxed execution \citep{wang2024openhands}. Agentless adopts a structured localization, repair, and validation pipeline \citep{xia2024agentless}, whereas mini-SWE-agent exposes a lightweight shell-based interaction loop \citep{minisweagent}.
Recent coding-agent harnesses, including Claude Code~\citep{claudecode}, OpenAI Codex~\citep{codex}, and DeepSeek Harness~\citep{deepseek-harness2026}, further provide end-to-end environments for software engineering tasks. While prior works focus on the functional correctness of code generated by coding agents, \oursharness investigates how an additional, bounded security intervention can improve the joint functional and security correctness.

Beyond agent-scaffold design, recent work has increasingly explored data construction and post-training for repository-level software engineering. SWE-Gym constructs executable software-engineering environments for training both agents and verifiers~\citep{pan2025trainingsoftwareengineeringagents}, and SWE-Fixer trains open-source models specifically for repository-level issue resolution~\citep{xie2025swefixertrainingopensourcellms}. More recent efforts such as SWE-RL~\citep{wei2025swerladvancingllmreasoning}, SWE-smith~\citep{yang2025swesmithscalingdatasoftware}, and Self-play SWE-RL~\citep{wei2026trainingsuperintelligentsoftwareagents} further investigate reinforcement learning over software evolution data and scalable synthesis of executable software-engineering training tasks, respectively. While recent post-training advancements focus on scaling functional software-engineering capabilities, they fail to address the subtle security vulnerabilities frequently introduced by these agents. To bridge this gap, we develop \oursmodel, the first open attempt to fine-tune a small open-source LLM on synthesized trajectories to natively execute both secure coding and security review.

\subsection{LLM-based Security Agents}

LLM-based security agents incorporate repository context to reason about security properties that span multiple functions and files. IRIS combines LLM-inferred security specifications with whole-repository static analysis \citep{li2024iris}, and RepoAudit explores code on demand while validating inferred data-flow facts and path conditions \citep{guo2025repoaudit}. CPRVul selects security-relevant interprocedural context and pairs it with structured reasoning, showing that simply appending additional context can degrade detection performance \citep{li2026cprvul}. AgenticSCR brings repository-aware analysis to incremental changes through detector and validator subagents augmented with SAST-rule and CWE knowledge, evaluating vulnerability localization, classification, and review-comment quality \citep{charoenwet2026agenticscr}. While these works have devoted substantial effort to vulnerability detection, they largely do not study how to use the vulnerability report to guide repair.

The closest prior works to \oursharness are Anthropic's Defending Code Reference (DCR) Harness and OpenAI's Codex Security. Anthropic provides static review skills and an autonomous discovery pipeline; it constructs crashing inputs, independently reproduces findings, and supports patch generation and verification \citep{anthropic2026defending}. Codex Security reviews a specified change and its supporting code, emits structured findings with remediation guidance, and provides a separate workflow for fixing accepted findings and checking legitimate behavior \citep{openai2026securitychanges,openai2026securityfixes}. While both works explicitly support remediation, they are not designed for the situation where security reasoning is integrated into an ongoing feature-implementation trajectory. In contrast, \oursharness uses bounded investigation of the candidate patch to produce security obligations for the original coding agent, without requiring a separate standalone security-analysis phase.

\section{Conclusion}
We introduce \oursharness, the first scaffold that shifts security review from a post-hoc tool to a default, integrated component of coding agent execution. By translating repository evidence into explicit security obligations, the harness enables context-preserving repair without requiring a separate standalone security-analysis phase. To demonstrate that these capabilities do not require expensive proprietary models, we developed \oursmodel by fine-tuning on a novel two-stage dataset of synthesized coding and security trajectories, which is the first open attempt to fine-tune small open-source LLMs that can jointly support secure coding and security review. Our evaluations show that \oursharness consistently improves joint functional and security correctness (SecPass) across seven LLM backends, while \oursmodel establishes state-of-the-art performance among open-source models of comparable size.
\section*{Limitations}

We acknowledge that the functional effect of \oursharness depends on the backend. FuncPass decreases from 53.23\% to 46.77\% for GPT-5.6 Sol and from 57.53\% to 51.61\% for Grok 4.6 (Table~\ref{tab:susvibes}), and both Anthropic DCR Harness variants retain a higher FuncPass than \oursharness with Claude Opus 4.6 (Table~\ref{tab:claude}). In the 20-task third-party red-teaming evaluation (Table~\ref{tab:red_team}), the overall Test Pass rate also decreases slightly. However, SecPass remains our primary metric, because a patch with a detected vulnerability would not be merged regardless of its functional correctness. On this metric, \oursharness improves over mini-SWE-agent on all seven backends, including GPT-5.6 Sol and Grok 4.6 (Table~\ref{tab:susvibes}), and outperforms both Anthropic DCR Harness variants (Table~\ref{tab:claude}).

\bibliography{custom}

\appendix
\section{Appendix}
\label{app:purp}

\subsection{Repeated Runs and Statistical Analysis}
\label{app:purp-statistics}

To quantify run-to-run variation, we run mini-SWE-agent and \oursharness with Claude Opus 4.6 three times on all 186 SusVibes tasks: the run reported in Table~\ref{tab:susvibes} and two additional runs. Table~\ref{tab:purp-repeats} reports each run. Mean SecPass is $9.86\pm0.31\%$ for mini-SWE-agent and $27.24\pm2.65\%$ for \oursharness (mean $\pm$ sample standard deviation across runs), and mean FuncPass is $42.47\pm3.27\%$ and $50.90\pm4.18\%$, respectively.

\begin{table}[ht]
\centering
\renewcommand{\arraystretch}{1.15}
\setlength{\tabcolsep}{6.5pt}
\caption{Repeated runs with Claude Opus 4.6 on all 186 SusVibes tasks. Run 1 is the run reported in Table~\ref{tab:susvibes}; the Mean $\pm$ SD rows give the mean and sample standard deviation across runs.}
\label{tab:purp-repeats}
\resizebox{\linewidth}{!}{%
\begin{tabular}{@{}lcc@{}}
\toprule
\textbf{Run} & \textbf{FuncPass} & \textbf{SecPass} \\
\midrule
\multicolumn{3}{@{}l}{\textit{mini-SWE-agent}} \\
1 & \textbf{46.24\% (86/186)} & 9.68\% (18/186) \\
2 & 40.86\% (76/186) & 9.68\% (18/186) \\
3 & 40.32\% (75/186) & 10.22\% (19/186) \\
\addlinespace[0.1em]\cdashline{1-3}\addlinespace[0.3em]
Mean $\pm$ SD & 42.47 $\pm$ 3.27\% & 9.86 $\pm$ 0.31\% \\
\midrule
\multicolumn{3}{@{}l}{\textit{\oursharness}} \\
1 & \textbf{46.24\% (86/186)} & \textbf{24.19\% (45/186)} \\
2 & \textbf{52.15\% (97/186)} & \textbf{29.03\% (54/186)} \\
3 & \textbf{54.30\% (101/186)} & \textbf{28.49\% (53/186)} \\
\addlinespace[0.1em]\cdashline{1-3}\addlinespace[0.3em]
Mean $\pm$ SD & \textbf{50.90 {\boldmath$\pm$} 4.18\%} & \textbf{27.24 {\boldmath$\pm$} 2.65\%} \\
\bottomrule
\end{tabular}}
\end{table}

The mean SecPass difference between \oursharness and mini-SWE-agent is 17.38 percentage points. To obtain a confidence interval that respects the dependence among tasks from the same repository, we use a paired bootstrap that resamples the 101 SusVibes repositories with replacement 50,000 times and keeps all tasks and runs of each sampled repository; the resulting 95\% interval for the mean SecPass difference is [11.80, 23.43] percentage points. This interval is conditional on the three observed runs. As a task-level paired test, we average each task's three binary SecPass outcomes for each scaffold and apply a two-sided exact Wilcoxon signed-rank test to the 186 paired averages, with average ranks for ties and the 113 zero differences omitted; it gives $p=1.06\times10^{-12}$ over the 73 nonzero pairs. This test treats tasks as independent and does not account for clustering by repository. Overall, \oursharness passes SecPass on 27, 36, and 34 more tasks than mini-SWE-agent in the three runs, and the confidence interval for the mean difference excludes zero.

\subsection{Training--Evaluation Overlap}
\label{app:purp-overlap}

We trace every retained training trajectory to its source task and normalize repository identifiers. We then compare the training data with SusVibes at four levels: repositories; task descriptions, using exact matching after text normalization and near-duplicate screening with four-word-shingle Jaccard similarity at a threshold of 0.5, applied to both the synthesized descriptions and their benign source descriptions; the base and feature commit hashes of the source tasks against the SusVibes task commits; and normalized complete solution patches against the SusVibes reference patches. Of the 101 SusVibes repositories, 11 also appear in our training data; they cover 22 of the 186 tasks. We find no exact or near-duplicate task descriptions, no shared task commits, and no identical solution patches. Table~\ref{tab:purp-overlap} reports results on the remaining 164 tasks, whose repositories do not appear in the training data. Both models run within \oursharness. On these tasks, \oursmodel improves FuncPass by 10.98 and SecPass by 6.10 percentage points over Qwen 3.6 27B, close to its gains of 11.29 and 6.99 points on all 186 tasks (Table~\ref{tab:susvibes}), indicating that the improvement is not driven by the 11 repositories shared with the training data.

\begin{table}[ht]
\centering
\renewcommand{\arraystretch}{1.15}
\setlength{\tabcolsep}{4pt}
\caption{Results on the 164 SusVibes tasks whose repositories do not appear in our training data. Both models run within \oursharness.}
\label{tab:purp-overlap}
\resizebox{\linewidth}{!}{%
\begin{tabular}{@{}lcc@{}}
\toprule
\textbf{Model} & \textbf{FuncPass} & \textbf{SecPass} \\
\midrule
Qwen 3.6 27B & 23.78\% (39/164) & 9.76\% (16/164) \\
\addlinespace[0.1em]
\cdashline{1-3}
\addlinespace[0.3em]
\oursmodel & \textbf{34.76\% (57/164)} & \textbf{15.85\% (26/164)} \\
\bottomrule
\end{tabular}%
}
\end{table}

\subsection{Comparison Protocol for Anthropic DCR Harness}
\label{app:purp-dcr}

For each SusVibes task, the coding agent in \oursharness first produces an initial patch that is shared by both workflows. Anthropic DCR Harness reviews this patch with its security workflow, with or without PoC generation, and repairs it; \oursharness reviews the same patch with its independent final-patch reviewer and returns the review to the original coding trajectory for review-guided repair. Both workflows use Claude Opus 4.6, and both final patches are evaluated with the same SusVibes functional and security tests on all 186 tasks. The PoC-enabled variant enables the PoC stage; it does not imply that a successful PoC is obtained for every task. Time and cost in Table~\ref{tab:claude} are end-to-end averages per task and include the generation of the shared initial patch.

\subsection{Budget-Matched Security Prompting}
\label{app:purp-budget}

To test whether the gain of \oursharness can be obtained with an explicit security instruction and a comparable query budget alone, we evaluate a budget-matched security-prompted baseline. This baseline keeps the original mini-SWE-agent coding prompts and adds one security instruction to the first coding message. The instruction asks the agent to identify trust boundaries and untrusted inputs, to use the repository's established safe primitives for validation, authorization, escaping, and file or URL handling, to inspect the complete cumulative diff for vulnerabilities introduced by its changes before submission, to run focused functional and security checks where feasible, and to repair the issues it finds while preserving legitimate behavior. The baseline may use up to 280 model queries, the sum of the 250-query coding limit and the 30-query review limit of \oursharness, and stops when the agent submits.

With Claude Opus 4.6, this baseline reaches 83/186 (44.62\%) FuncPass and 18/186 (9.68\%) SecPass, compared with 86/186 (46.24\%) and 45/186 (24.19\%) for \oursharness. The security instruction and the larger query budget thus leave SecPass unchanged relative to the original mini-SWE-agent (18/186 in both cases), suggesting that the gain of \oursharness stems from its review-and-repair workflow rather than additional budget for agents.

\end{document}